%% file: ArXiv.tex
\documentclass[letterpaper]{article} % DO NOT CHANGE THIS
\usepackage[preprint]{aaai2027}  % Suppress the AAAI copyright notice in this preprint.
\usepackage[hyphens]{url}  % DO NOT CHANGE THIS
\usepackage{graphicx} % DO NOT CHANGE THIS
\usepackage{natbib}  % DO NOT CHANGE THIS AND DO NOT ADD ANY OPTIONS TO IT
\usepackage{caption} % DO NOT CHANGE THIS AND DO NOT ADD ANY OPTIONS TO IT
\usepackage[linesnumbered,ruled,noend]{algorithm2e}
\usepackage{algpseudocode}
\makeatletter
\def\ALG@displayentity{%
   \hangindent=\ALG@tlm
   \hangafter=1
   \ifx\ALG@text\ALG@x@notext
      \let\ALG@text\relax
   \fi
   \ALG@text%
}
\makeatother
\usepackage{amsthm}
\usepackage{amsmath}
\usepackage{amssymb}
\usepackage{array} 
\usepackage{multirow}
\usepackage{colortbl}
\definecolor{earthyellow}{HTML}{E1A95F}
\usepackage{makecell}

\newtheorem{proposition}{Proposition}
\usepackage{pifont}

\newcommand\cparagraph[1]{\vspace{0.6mm}\noindent\textbf{#1.}}

\usepackage{newfloat}
\usepackage{listings}
\DeclareCaptionStyle{ruled}{labelfont=normalfont,labelsep=colon,strut=off} % DO NOT CHANGE THIS
\DeclareFloatingEnvironment[fileext=lst,placement={tb},name=Listing]{listing}
\usepackage{booktabs}

\title{Decentralized Planning-Coordination Refinement \\via Exploration of Temporary Constraint Violations}
\author {
    Chuhao Qin\textsuperscript{\rm 1}, 
    Srijoni Majumdar\textsuperscript{\rm 1}, 
    Evangelos Pournaras\textsuperscript{\rm 1, \rm 2}
}
\affiliations{
    \textsuperscript{\rm 1}School of Computer Science, University of Leeds, UK\\ 
    \textsuperscript{\rm 2}School of Electrical Engineering, LUT University, Finland\\
    \{C.Qin, S.Majumdar, E.Pournaras\}@leeds.ac.uk
}

\begin{document}

\maketitle

\begin{abstract}
From factory scheduling to robot fleets, AI systems rely on autonomous agents that pursue individual goals while competing for limited resources. Their success depends on both how well agents coordinate and the alternative actions they generate before coordination begins. Poor alternatives may yield inefficient outcomes or make coordination infeasible, regardless of the coordination method used. To address this challenge, we introduce \textsc{Compass}, a decentralized planning-coordination refinement framework for discrete-choice combinatorial optimization problems. Agents first optimize their selections from alternatives derived from an earlier reference optimization process, ensuring that a high-performing feasible solution remains available. Coordination outcomes then guide agents to refine their alternatives and improve subsequent selections. Furthermore, \textsc{Compass} improves decentralized coordination approaches by permitting temporary constraint violations during exploration, which helps prevent the search from stalling and improves the results of coordination. Experiments on scheduling and routing problems show that the novel interplay of iterative refinement and temporary constraint violations produces significant performance improvements compared to state-of-the-art approaches. The results further suggest a new fundamental avenue for multi-objective, multi-agent optimization in which planning and coordination jointly evolve the decision spaces without additional training.
\end{abstract}

%     \link{Code}{https://github.com/TDI-Lab/COMPASS.}
%     \link{Extended version}{https://arxiv.org/abs/2612.11549}

\section{Introduction}
Decentralized multi-agent coordination requires agents to make local decisions toward a common objective~\cite{jiang2024settling}. Each agent makes its own decisions based on its goals or preferences. This work studies the discrete-choice setting in which each agent selects one plan from a finite set of alternatives and the selected plans must jointly satisfy shared resource constraints. In scheduling, agents (job owners) assign jobs to machines and determine when each job should be processed. In routing, agents (robots) choose how and when to move through a shared map. In both cases, individually desirable decisions can compete for the same limited resources. Job owners may prefer low-cost machines that are in heavy demand, while robots may prefer short routes that overlap in space and time~\cite{zhou2024decentralized,keskin2024decentralized}. Coordination resolves these resource conflicts, satisfies resource constraints, and balances system performance with individual preferences. This task becomes particularly challenging in decentralized settings because each agent controls its own decisions and has only partial information about the choices of others.

Before coordination, each agent should independently decide in which way to perform its task. Since a single plan provides no flexibility for resolving resource competition, each agent offers several alternatives. However, existing research largely studies alternatives and coordination separately: local planners generate high-quality or diverse alternatives~\cite{petit2015finding,baste2022diversity}, while decentralized coordination methods assume these alternatives are fixed and select one per agent~\cite{deng2026gdba}. These independently generated alternatives can make coordination harder: preferred machine assignments can occupy the same machine, while individually valid robot paths can collide when combined. Prior work has used coordination outcomes to revise a current solution or guide subsequent local responses~\cite{hong2011optimal,okumura2021iterative}. Yet a collective outcome does not directly reveal which alternatives each agent should add, retain or replace. The missing capability is therefore neither better local planning nor more effective coordination in isolation, but a mechanism that turns the results of coordination into improved local decision spaces. This raises our central question: \textit{How can agents use the results of coordination to refine their planning alternatives for a subsequent coordination improvement?}
% Such refinement should work without full access to other agents' alternatives, cover different balances between individual preferences and system performance, and reduce conflicts across agents. 

To answer this question, we introduce \textsc{Compass} (\underline{CO}ordinated \underline{M}ulti-agent \underline{P}reference-\underline{A}ware \underline{S}olution \underline{S}election), a new framework that refines local alternatives through decentralized coordination. \textsc{Compass} starts from a feasible joint solution produced by an existing centralized or decentralized solver~\cite{wang2023flexible,okumura2024engineering}. This solution provides a verified example of how all agents can act together without violating resource constraints. Each agent uses it as a reference when generating new alternatives. By keeping the current choices of the other agents fixed, the agent can evaluate whether a newly generated alternative better satisfies its preferences, how it affects system performance, and whether it conflicts with the current actions of others. The reference therefore provides the context that is missing when each agent plans independently. After the local decision spaces have been refined, the agents coordinate their choices again. The best feasible result becomes the reference for the next refinement. Repeating this process allows planning and coordination to support each other: refinement provides more useful options for coordination, while coordination reveals where further refinement is needed. Because each refinement round only adds alternatives while retaining the current feasible reference, the best solution found cannot deteriorate across refinement rounds.

Even with this assurance, improving on the reference can be difficult. A better collective outcome often requires several agents to change their decisions together. Yet existing decentralized coordination methods~\cite{okumura2021iterative,majumdar2023discrete,keskin2024decentralized} that forbid every constraint violation could reject the first change and fall back to the reference solution. This problem is particularly severe when agents have incomplete information and filter their alternatives using only the currently aggregated choices. To address this limitation, \textsc{Compass} keeps the current feasible solution as a fallback and penalizes temporary constraint violations during search. This gives agents a chance to make changes that will conflict individually but work together, potentially improving how well their preferences are met at a similar system inefficiency. The new combination can then serve as the reference for the next refinement round.

In summary, our contributions are as follows: (1) We propose \textsc{Compass}\footnote{Our code is available at: https://github.com/TDI-Lab/COMPASS.}, a novel decentralized framework that uses the best feasible solution found during coordination as a reference for refining each agent's alternatives before the next coordination round. (2) We introduce a temporary constraint violation rule for decentralized coordination under hard constraints. This rule is instantiated in collective learning~\cite{pournaras2018decentralized}, where it finds better feasible outcomes than decentralized baselines under matched time budgets. (3) In flexible job shop scheduling and multi-agent pathfinding, we show a mutually reinforcing interplay between planning refinement and temporary infeasible exploration: it reaches better feasible references, while reference-based refinement generates high-quality local alternative plans that improve subsequent coordination.

\section{Related Work}
\cparagraph{Local planning and alternatives}
Strong combinatorial optimization solvers typically produce a feasible solution with strong performance for a specified objective. Model-based methods such as CP-SAT support scheduling under complex constraints~\cite{cpsatlp}, while search-based methods including PIBT and LaCAM efficiently construct collision-free routes~\cite{okumura2022priority,okumura2023lacam,okumura2024engineering}. Learning-based approaches have also been developed for scheduling and routing~\cite{wang2023flexible,heydaribeni2024distributed,berto2026parco}. Different from these centralized methods, recent studies on decentralized coordination consider local alternatives and preferences. These methods generate alternatives that differ from one another while retaining solution quality~\cite{petit2015finding,baste2022diversity,hanaka2022computing}. Multi-objective neural methods similarly generate solutions covering different objective trade-offs~\cite{chen2023neural}. Nevertheless, these approaches do not evaluate whether alternatives generated independently by different agents can be combined effectively during subsequent decentralized coordination. 
% \textsc{Compass} instead retains a feasible solution from an existing solver and uses coordination outcomes to refine the alternatives available to each agent.

\cparagraph{Decentralized coordination over local alternatives}
Negotiation and auction methods coordinate agents by revising their current paths, assignments, bids, or resource prices. In routing, agents negotiate or modify paths when conflicts arise~\cite{machida2019polynomial,eran2021decentralized,keskin2024decentralized}. In scheduling, auctions and local update mechanisms resolve competing assignments and construct a consensus schedule~\cite{liu2022iterative,abbaas2024multi,zhou2024decentralized}. Distributed constraint optimization provides a broader framework in which agents coordinate variable assignments from predefined domains using local costs and constraints~\cite{liao2025local,liu2026distributed}. Methods such as Damped Max-Sum and DGLS improve the efficiency of this distributed search~\cite{cohen2020governing,deng2026gdba}. Decentralized collective learning instead selects one alternative per agent using aggregate information and inexpensive local evaluations~\cite{shan2023noise,shan2024many}. I-EPOS has been applied to energy management and scheduling and extended to enforce hard constraints~\cite{narayanan2023collective,majumdar2023discrete}. Although these methods differ in communication and search, they coordinate decisions within the alternatives currently supplied by agents. Negotiation may revise a proposal to resolve the current interaction, but it does not systematically use the resulting feasible outcome to reconstruct each agent's local decision space for subsequent coordination.

\cparagraph{Feedback from coordination and temporary constraint violations}
Several methods use information from collective optimization to guide subsequent decisions, including the market-based planning~\cite{hong2011optimal}, iterative multi-agent pathfinding refinement~\cite{okumura2021iterative}, and policy space response oracles~\cite{bighashdel2024policy}. Moreover, infeasible states have been explored to overcome restricted search: MAPF-LNS2 repairs colliding paths~\cite{li2022mapf}, NeuOpt searches both feasible and infeasible regions~\cite{ma2023learning}, and DGLS adapts constraint penalties to escape poor local optima~\cite{deng2026gdba}. These infeasible search methods use constraint violations to guide the repair or improvement of the current joint solution. In contrast, \textsc{Compass} uses the improved feasible solutions found through penalized exploration as references for refining agents' local plan sets, opening up high flexibility to agents and new combinations for the next round of decentralized coordination.

\begin{figure*}[!t]
    \centering
    \includegraphics[width=\linewidth]{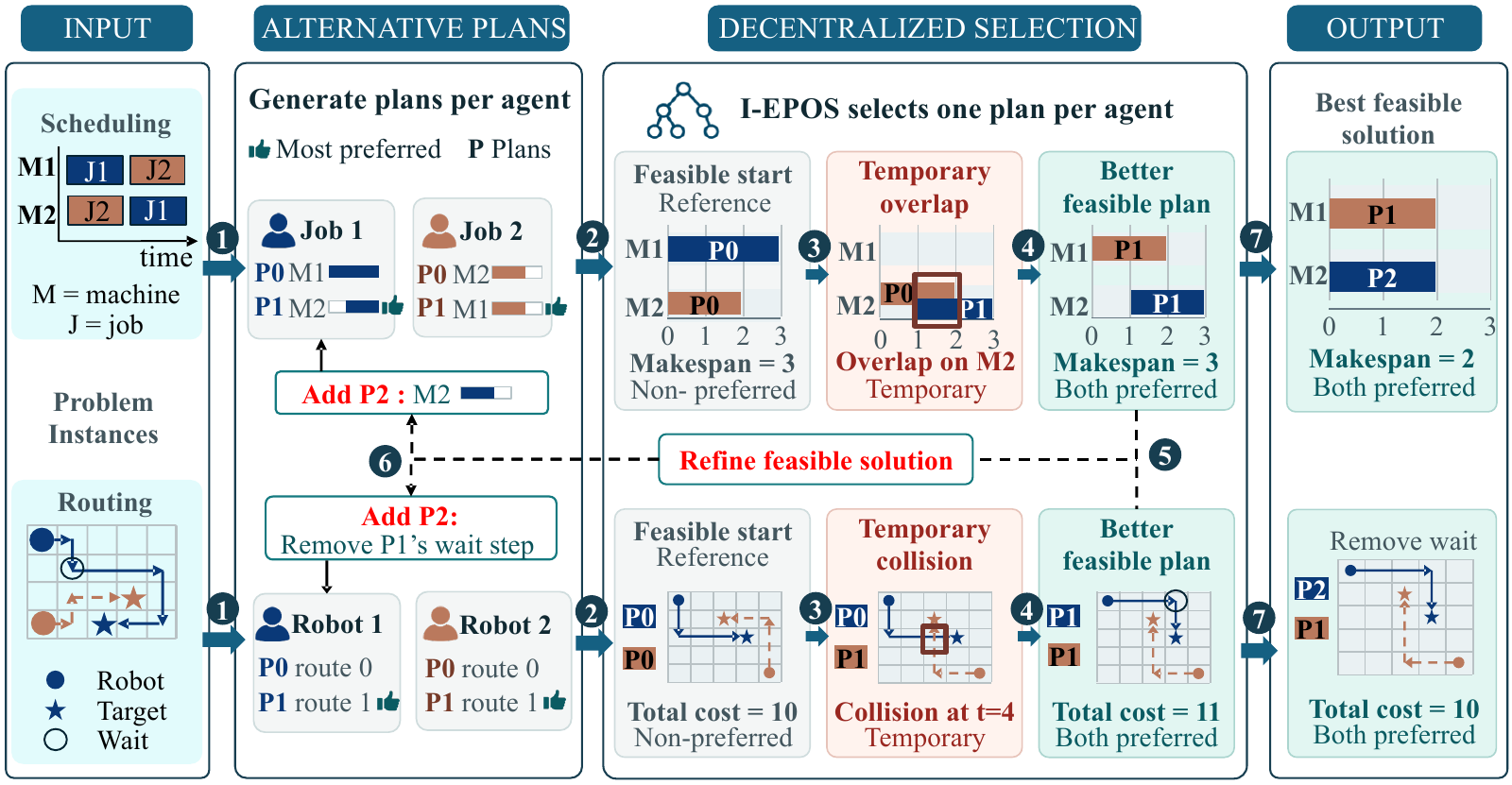}
    \caption{
     How \textsc{Compass} solves the problem in scheduling and routing. In scheduling, each plan assigns operations to machines and start times. The goal is to minimize makespan while accommodating job owners' machine preferences. Job~1's proposed switch to M2 temporarily overlaps with Job~2's plan. Job~2 switches to M1, resolving the overlap and giving both jobs their preferred machines. Refinement then reduces makespan by starting Job~1 earlier. In routing, each plan specifies a timed path, and the goal is to minimize the sum of costs (robots' arrival times). Robot~2's proposed switch to its preferred route creates a temporary collision, while Robot 1 resolves the collision by switching to its preferred route, which includes a one-step wait to avoid Robot 2’s original path. Refinement removes that wait and reduces the sum of costs.
    }
    \label{fig:method_pipeline}
\end{figure*}

\section{Method} \label{sec:method}
Figure~\ref{fig:method_pipeline} illustrates how \textsc{Compass} alternates between planning and coordination. Starting from a feasible joint solution, each agent keeps its reference plan and generates alternatives that reflect its preferences. The agents coordinate to select one plan each based on I-EPOS collective learning~\cite{pournaras2018decentralized}. We extend this method to new one where agents can explore combinations with temporary conflicts while keeping the best feasible solution found so far. They use that solution as a reference to refine their plans, then resume coordination with the updated alternatives. When the time budget ends, \textsc{Compass} returns the best feasible solution it found for the chosen trade-off between the system objective and agents' preferences.

\subsection{Decentralized planning-coordination model} \label{sec:compass_model}
Let $\mathcal{N}=\{1,\ldots,N\}$ be the set of agents. An alternative is a plan available to one agent. Each agent $n\in\mathcal{N}$ has a local plan set $\mathcal{P}_n=\{\mathbf{p}_n^1,\ldots,\mathbf{p}_n^{K_n}\}$ of size $K_n$. Each alternative is a plan $\mathbf{p}_n^i \in \mathbb{R}_{\geq 0}^D$, $i=1,\ldots,K_n$, encoded as a $D$-dimensional usage vector whose entries record which resources the plan uses and when. Every alternative satisfies its agent’s domain-specific constraints, such as task precedence, resource eligibility and temporal requirements in scheduling, or valid movements, endpoints and time limits in routing.

We also define a binary mixed-integer model for alternative selection that accounts for preferences. Let $\mathbf{x}=\{x_{n,i}\mid n\in\mathcal{N},\ i=1,\ldots,K_n\}$, where $x_{n,i}=1$ if agent $n$ selects the alternative represented by $\mathbf{p}_n^i$ and $x_{n,i}=0$ otherwise. The aggregate usage is the sum of all selected plans:
\begin{equation}
    \mathbf{g} = \sum_{n=1}^{N}\sum_{i=1}^{K_n} \mathbf{p}_n^i \cdot x_{n,i}.
\end{equation}
Each plan has a local discomfort $f_L(\mathbf{p}_n^i) \in[0,1]$ (i.e., the preference cost of the plan), while $f_G(\mathbf{g})$ denotes the domain-level system objective, such as makespan or sum of costs~\cite{stern2019multi,wang2023flexible}. Let $\mathbf{g}^{\mathrm{r}}$ be the aggregate usage of the initial reference solution. The reference plans assigned to all agents thus define $\mathbf{g}^{\mathrm{r}}=\sum_{n=1}^N \mathbf{p}_n^{\mathrm{r}}$. We normalize the system objective by the reference value:
\begin{equation}
\widehat f_G(\mathbf{g})=
\frac{f_G(\mathbf{g})}
{\max\{f_G(\mathbf{g}^{\mathrm{r}}),\epsilon_0\}},
\end{equation}
where $\epsilon_0>0$ is a numerical safeguard. Thus, $\widehat f_G(\mathbf{g}^{\mathrm{r}})=1$; values below one improve the system objective relative to the reference, whereas values above one represent degradation. We also define the average discomfort as
\begin{equation}
\overline f_L(\mathbf{x})=
\frac{1}{N}
\sum_{n=1}^{N}\sum_{i=1}^{K_n}
f_L(\mathbf{p}_n^i) \cdot x_{n,i}.
\end{equation}
Therefore, the resulting problem is formulated as follows:
\begin{equation}
    \min_{\mathbf{x}} \; J_\beta(\mathbf{x})=(1-\beta) \cdot \widehat f_G(\mathbf{g})+ \beta \cdot \overline f_L (\mathbf{x})
    \label{eq:compass_model} 
\end{equation}
\begin{align}
\text{s.t.}\qquad
& \sum_{i=1}^{K_n} x_{n,i}=1,
\quad \forall n\in\mathcal{N},
\label{eq:constraint_plan}
\\
&
x_{n,i}\in\{0,1\},
\quad \forall n\in\mathcal{N},\; i=1,\ldots,K_n,
\label{eq:constraint_binary}
\\
&
V(\mathbf{g})=
\sum_{d=1}^D
\max\{0,\mathbf{g}_d-1\} = 0.
\label{eq:constraint_global}
\end{align}
Objective~(\ref{eq:compass_model}) minimizes the combined cost $J_\beta$, where $\beta \in [0,1]$ controls the tradeoff between normalized system inefficiency and average local discomfort. A larger $\beta$ gives more weight to reducing average discomfort. Constraint~(\ref{eq:constraint_plan}) requires each agent to select exactly one alternative, constraint~(\ref{eq:constraint_binary}) enforces binary choices, and constraint~(\ref{eq:constraint_global}) captures shared constraints across agents. For example, if two jobs use the same machine at the same time, that slot has $g_d=2$ and contributes one unit to the violation value $V(\mathbf{g})$.

\subsection{Alternative Plan Generation} \label{sec:plan_generation}
Algorithm~\ref{alg:plan_generation} builds each agent's initial plan set before decentralized selection. The initial reference serves two purposes. Its plans provide a feasible fallback, and its resource usage gives a common context for checking new plans. The algorithm first tries to schedule each candidate while holding the other agents' reference plans fixed. If this yields too few candidates, it searches for compatible changes among a small group of agents. It then selects up to $K_{\max}$ distinct plans per agent to cover different trade-offs between discomfort and performance~\cite{baste2022diversity}.

\cparagraph{Generating candidates against the reference}
For each agent $n$, the domain generator uses the agent's reference plan and preferences to propose candidates. In scheduling, a candidate specifies a sequence of eligible machines for the job's operations. In routing, it specifies a path from the robot's start to its goal. The generator assigns operation times or adds waits around the resources reserved by the other agents. For a resulting timed plan $\mathbf{p}_n$, the replacement has aggregate usage $\mathbf{g}^{\mathrm{r}}-\mathbf{p}_n^{\mathrm{r}}+\mathbf{p}_n$. The generator checks that this replacement has zero shared-constraint violations. It stores feasible plans in the candidate pool $\mathcal{F}_n$, which already contains $\mathbf{p}_n^{\mathrm{r}}$. For a candidate blocked by a resource conflict, it records which agents' reference plans prevented the placement.

\cparagraph{Repairing candidates with conflicting agents}
When an agent's pool has fewer than $K_{\max}$ plans, the search makes a bounded number of attempts to recover candidates blocked in the first pass. For each such candidate it forms a neighborhood $H_n$ of at most $H_{\max}$ agents, including $n$ and selected agents whose reference plans caused the conflict~\cite{li2022mapf}. The search reschedules the candidate together with plans for these agents. All agents outside $H_n$ keep their reference plans. In a successful repair, the replacement plans $(\mathbf{q}_j)_{j\in H_n}$ are individually valid and satisfy the following conditions:
\begin{equation}
V\!\left(\mathbf{g}^{\mathrm{r}}+
\sum_{j\in H_n}(\mathbf{q}_j-\mathbf{p}_j^{\mathrm{r}})\right)=0.
\label{eq:neighborhood_search}
\end{equation}
For example, two jobs can be rescheduled together when one job's proposed machine is occupied by the other. The procedure adds each distinct repaired plan to its owner's candidate pool. Feasibility here applies to the repaired combination. The decentralized selection stage checks the combination it ultimately chooses.

\cparagraph{Selecting the initial plan sets}
To compare the candidates in each pool, let $c_n(\mathbf{p})$ be the makespan obtained by replacing job $n$'s reference completion time with its candidate completion time, or the arrival time of robot $n$'s candidate path. Let $c_n^{\mathrm r}$ be the corresponding reference cost. The relative performance loss is formulated as follows:
\begin{equation}
\Delta_n(\mathbf{p})=
\frac{\max\{0,c_n(\mathbf{p})-c_n^{\mathrm r}\}}
     {\max\{1,c_n^{\mathrm r}\}}.
\label{eq:budget}
\end{equation}
A budget of $\varepsilon=0.05$ admits up to a $5\%$ cost increase over a positive reference cost. For each budget $\varepsilon$ in the fixed set $\mathcal{E}$, the procedure nominates the eligible candidate with lowest discomfort, which is formulated as below:
\begin{equation}
\mathbf{p}_n^\varepsilon\in
\arg\min_{\substack{\mathbf{p}\in\mathcal{F}_n\\
                    \Delta_n(\mathbf{p})\leq\varepsilon}}
f_L(\mathbf{p}).
\label{eq:plan_filtering}
\end{equation}
Among plans with equal discomfort, it favors smaller loss. It retains the reference first, prioritizes the plans with lowest discomfort and lowest loss, then considers the budget nominees. In routing, it also gives priority to plans from a selected feasible repair. Each distinct plan takes one slot, even if several budgets nominate it. When slots remain, the procedure considers plans that are non-dominated in discomfort and loss before filling remaining slots from the rest of the pool. The appendix describes the domain-specific candidate generators.

\begin{algorithm}[!t]
\caption{Generation of initial plan sets}
\label{alg:plan_generation}
\KwIn{Reference plans, agent preferences, budgets $\mathcal E$, pool target $K_{\max}$, neighborhood cap $H_{\max}$}
\ForEach{agent $n$}{
    Initialize $\mathcal F_n$ with the reference plan\;
    Generate and schedule candidates against the other agents' fixed reference plans\;
    Store feasible plans and record resource blockers\;
}
\ForEach{agent $n$ with fewer than $K_{\max}$ candidates}{
    Try bounded repairs with recorded blockers, keeping outside plans fixed\;
    Add distinct plans from feasible repairs to their owners' pools\;
}
\ForEach{agent $n$}{
    Start $\mathcal P_n$ with the reference plan\;
    Rank candidates by the priorities above, including the budget nominees from Eq.~\eqref{eq:plan_filtering}\;
    Retain up to $K_{\max}$ distinct plans\;
}
\KwOut{Initial plan sets $\{\mathcal P_n\}_{n\in\mathcal N}$}
\end{algorithm}

\subsection{Decentralized Selection under Shared Constraints} \label{sec:compass_selection}
The decentralized selection part of \textsc{Compass} extends the hard-constraint version of I-EPOS~\cite{majumdar2023discrete}. Both methods coordinate decisions over a tree~\cite{pournaras2018decentralized}. During the bottom-up pass, each agent considers changes from its child sub-trees and chooses one of its own plans. It sends aggregate resource usage and discomfort to its parent. In the top-down pass, decisions propagate from the root to determine which changes are carried forward. Once I-EPOS has found a feasible solution, it screens out changes that will violate shared constraints under the choices currently visible
to the agent. In the scheduling example in Figure~\ref{fig:method_pipeline}, Job~1's proposed switch to M2 overlaps with Job~2's plan. I-EPOS can rule out that switch before Job~2 considers moving to M1. If both jobs switch, the overlap disappears, both jobs use their preferred machines, and makespan stays the same.

Here, our method uses the score $J_\beta(\mathbf{x})+\lambda \cdot V(\mathbf{g})$ both to decide which changes from child sub-trees to include and to choose among local plans. The penalty weight $\lambda>0$ determines how much a violation adds to the score. A temporarily conflicting proposal can remain under consideration if its penalized score is competitive, giving other agents a chance to make compensating changes. Our method starts with the feasible reference and replaces the best solution found so far only when a complete proposal passes the shared constraint check ($V(\mathbf{g})=0$) and has a lower $J_\beta$. It carries the best feasible solution across sampled tree mappings~\cite{nikolic2019structural}. \textsc{Compass} uses it as the working reference for refinement and returns the best feasible solution when the time budget ends. The appendix details branch approval and local plan selection.

\subsection{Refinement of alternative plans}
At a scheduled refinement point, \textsc{Compass} uses the best feasible solution found so far at the current weight $\beta$ as the working reference for refining the agents' alternatives, see Algorithm~\ref{alg:plan_refinement}. Let $\mathbf{x}^{\star}$ denote this solution, $\mathbf{p}_{n}^{\star}$ be the plan selected by agent $n$, and $\mathbf{g}^{\star}=\sum_{n=1}^{N}\mathbf{p}_{n}^{\star}$ be the corresponding aggregate usage. Within the refinement time budget, \textsc{Refine} makes small changes to $\mathbf{p}_{n}^{\star}$ for
agent $n$ while keeping the plan individually valid (line~1). These changes modify the resource and time assignments in the plan. In scheduling, refinement can shift operation start times, whereas in routing, it can remove unnecessary waits or add waits before a collision~\cite{wilouwou2025preferences,li2022mapf}. Let
$\widetilde{\mathbf{p}}_{n}$ denote the refined plan and $\widetilde{\mathbf{x}}$ the joint solution obtained by replacing $\mathbf{p}_{n}^{\star}$ with this plan while holding all other plans
in the working reference fixed. The refined plan is added to $\mathcal{P}_{n}$ as a new alternative only if $\widetilde{\mathbf{x}}$ satisfies the shared constraints and does not increase the combined
objective (line~2). The working reference is then updated (line~4), and refinement continues until its time budget is exhausted. The decentralized selection of \textsc{Compass} then resumes coordination using the refined plan sets for the remaining time.

\begin{algorithm}[!t]
% \footnotesize
\caption{Refinement of alternative plans}
\label{alg:plan_refinement}
\KwIn{Agent $n$, plan set $\mathcal{P}_n$, best feasible solution $x^\star$}
     Refine the selected plan to generate $\widetilde{\mathbf{p}}_n=Refine(\mathbf{p}_n^\star)$\;
     \If{$V( \mathbf{g}^{\star}-\mathbf{p}_{n}^{\star}+\widetilde{\mathbf{p}}_n)=0$ and $J_\beta(\widetilde{\mathbf{x}}) \leq J_\beta(\mathbf{x}^\star)$}{
        Add $\widetilde{\mathbf{p}}_n$ to $\mathcal{P}_n$\;
        $\mathbf{p}_n^* \leftarrow \widetilde{\mathbf{p}}_n$, $\mathbf{x}^\star \leftarrow \widetilde{\mathbf{x}}$, $\mathbf{g}^{\star}=\mathbf{g}^{\star}-\mathbf{p}_{n}^{\star}+\widetilde{\mathbf{p}}_n$\;
     }
\KwOut{Refined plan set ${\mathcal{P}_n}$}
\end{algorithm}

\section{Experimental Evaluation}
We evaluate \textsc{Compass} on two representative multi-agent domains with hard constraints: flexible job shop scheduling (FJSP) and multi-agent pathfinding (MAPF), which represent scheduling and routing, respectively~\cite{wang2023flexible,stern2019multi}. These domains have different alternatives, reference solvers, and shared constraints, but both use the common plan-vector representation. Since the original benchmarks omit preferences, we generate reproducible preference profiles for the agents in each instance. Additional details are provided in the appendix.

\subsection{Experimental settings}
\cparagraph{Flexible job shop scheduling}
In FJSP, each of the $N$ agents represents a job to be scheduled on a limited set of machines. Each job consists of operations executed in a fixed order, and each operation has a set of eligible machines and processing times that depend on the machine. The system objective $f_G$ is the makespan, the time when the last job finishes. The local constraint $\Phi_n$ enforces operation precedence and assignments to eligible machines, while the global constraint $\Phi_G$ enforces machine capacity, i.e., each machine processes at most one job at a time. The reference schedule is generated by OR-Tools CP-SAT~\cite{cpsatlp}. Each plan $\mathbf{p}_n^i$ is a binary usage vector whose active entries mark machine occupancy over time. Preference penalties apply to choices among eligible machines~\cite{zhou2024decentralized}. For each operation, we designate one eligible machine as preferred. For some operations, the default rule picks the eligible machine that can process the most operations in the instance. For the rest, it picks the eligible machine with the fewest preferred assignments so far. The discomfort of a job is the fraction of its operations assigned to a machine other than the preferred one. The raw generator constructs alternatives by changing the assignments of operations to eligible machines and adjusting operation start times.

\cparagraph{Multi-agent pathfinding}
In MAPF, $N$ agents (e.g., robots or vehicles) should move from specified start locations to their goals on a shared map without collisions. The system objective $f_G$ is the sum of costs, defined as the sum of the agents’ arrival times. The local constraint $\Phi_n$ enforces the time window and map validity (e.g., walls and map boundaries) for a single-agent route, while the global constraint $\Phi_G$ prevents vertex and edge conflicts among agents, including traversal of the same edge in opposite directions. The reference path set is generated by the state-of-the-art approach LaGAT~\cite{jain2026graph}. Each plan is a binary usage vector whose active entries mark the use of vertices and edges over time. Preference penalties apply to spatial choices~\cite{keskin2024decentralized}. In the default setting, each robot's preferred route passes through its assigned waypoint when reachable. Several robots can share a waypoint. The preferred corridor consists of free cells on the route or one grid step away. Discomfort is the mean normalized distance of path cells from the corridor, counting consecutive repeats of a cell only once. A robot whose path stays inside the corridor can therefore wait to avoid a collision and still have zero discomfort, even if it arrives later.

\subsection{Experimental results}
We evaluate $200$ instances per FJSP setting (20 jobs with 5 machines or 40 jobs with 10 machines) and $1{,}000$ per MAPF setting (16 or 32 robots on $21\times21$ mazes). Within each comparison, we use the same instances and score plans against the same preference profiles. Additionally, \textsc{Compass} starts with at most $K_{\max}=64$ alternatives per agent and spends $0.5$~s of its 8~s coordination budget on one refinement round at the midpoint.

\begin{figure}[!t]
    \centering
    \includegraphics[width=\linewidth]{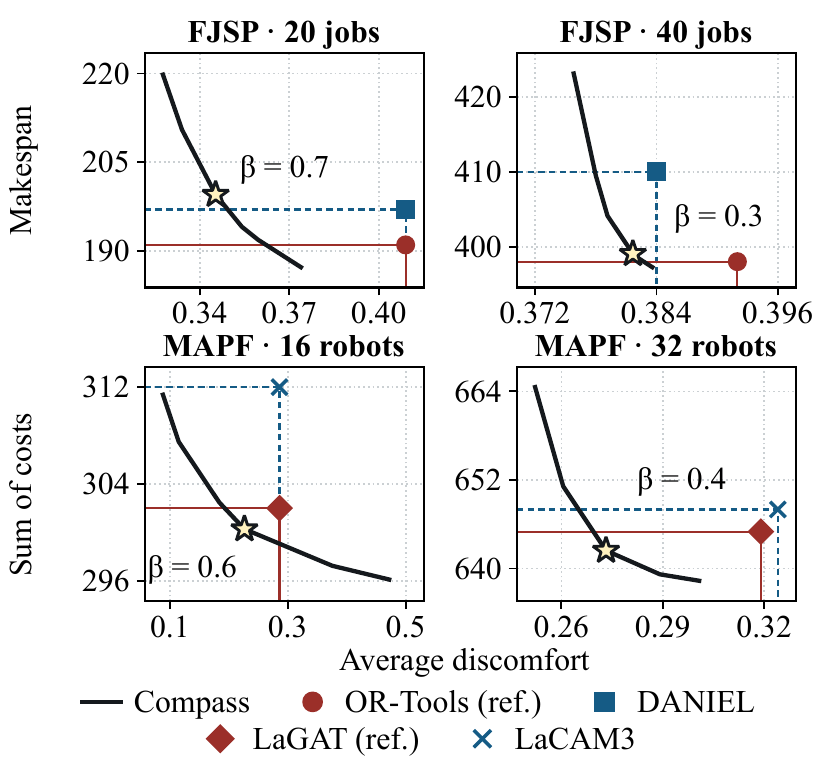}
    \caption{End-to-end comparison and system–preference trade-offs. Curves show \textsc{Compass} across tested $\beta$ values; red and blue markers show baselines that optimize only the system objective. Stars denote the selected Pareto points and their $\beta$ values.}
    \label{fig:combined_tradeoff}
\end{figure}

\cparagraph{End-to-end performance}
We compare \textsc{Compass} with the reference solvers, OR-Tools~\cite{cpsatlp} and LaGAT~\cite{jain2026graph}, and with state-of-the-art end-to-end baselines for the scheduling and routing domains: DANIEL~\cite{wang2023flexible} for FJSP and LaCAM3~\cite{okumura2024engineering} for MAPF. These baselines optimize only the domain-level objective, i.e., the makespan for FJSP or sum of costs for MAPF, and do not consider agent discomfort when generating solutions. We therefore compare the system objective and average discomfort directly. To examine different system–preference balances, we vary $\beta$ in \textsc{Compass}, starting from the same base plan sets and rerunning selection with $\beta$-specific refinement. Figure~\ref{fig:combined_tradeoff} shows that \textsc{Compass} achieves lower discomfort at matched or lower system objective levels. Based on linear interpolation between adjacent \textsc{Compass} points, it reduces average discomfort relative to OR-Tools by $11.4\%$ and $2.4\%$ in the 20- and 40-job FJSP settings, respectively, and relative to DANIEL by $14.6\%$ and $1.6\%$. In the 16- and 32-robot MAPF settings, the reductions are $32.5\%$ and $15.5\%$ relative to LaGAT, and at least $69.2\%$ and $18.2\%$ relative to LaCAM3. Thus, \textsc{Compass} improves preference alignment while matching the system inefficiency of methods designed solely for the system objective.
% Note that LaGAT still has probability to find an infeasible solution, leading to less than 1.0 success rate (see Table.~\ref{tab:main-plan-pool-quality}).

\cparagraph{Reuse across system preference trade-offs}
Computing the initial reference and generating the base plan sets require $43.66$--$69.32$ seconds, whereas the process of coordination and refinement in Figure~\ref{fig:combined_tradeoff} takes only $8$ seconds per run. Each run starts from the same base sets and refines its own working sets for the chosen $\beta$. The results in Figure~\ref{fig:combined_tradeoff} also show that further discomfort reductions increase the system objective. This sensitivity is stronger in the larger tested instances (e.g., 40-job FJSP and 32-robot MAPF): small reductions in discomfort can cause high increases in makespan or sum of costs. The selected Pareto points therefore occur at lower $\beta$ values for 40-job FJSP and 32-robot MAPF than for the smaller tested instances (20-job FJSP and 16-robot MAPF). Since lower $\beta$ places more weight on the system objective, agents collectively accept greater local compromise to avoid a high loss in system performance.

\begin{table}[!t]
\centering
\caption{Alternative-set quality and coordination outcomes in the plan generation ablation.}
\label{tab:main-plan-pool-quality}
\renewcommand{\arraystretch}{1.16}
\resizebox{\linewidth}{!}{
\begin{tabular}{l|ccc!{\vrule width 1.2pt}ccc}
    \Xhline{1.2pt}
    Domain
    & \multicolumn{3}{c!{\vrule width 1.2pt}}{\textbf{FJSP: 40 jobs}}
    & \multicolumn{3}{c}{\textbf{MAPF: 32 robots}} \\
    \hline
    \rule[-0.8ex]{0pt}{2.4ex}Metrics
    & Disc. & \raisebox{-0.25ex}{$\overline{K}_n$} & SR / IR
    & Disc. & \raisebox{-0.25ex}{$\overline{K}_n$} & SR / IR \\
    \hline
    \textit{No-Ref}
    & 0.349 & 64 & 0.0 / N/A
    & 0.253 & 64 & 0.09 / 0.0 \\
    \textit{No-Search}
    & 0.354 & 64 & 1.0 / 0.0
    & 0.262 & 64 & 0.99 / 0.0 \\
    \textit{No-Pref}
    & 0.499 & 13 & 1.0 / 0.74
    & 0.345 & 6 & 0.91 / 0.80 \\
    \textbf{\textsc{Compass}}
    & 0.381 & 64 & \textbf{1.0} / \textbf{0.97}
    & 0.310 & 25 & \textbf{0.99} / \textbf{0.99} \\
    \Xhline{1.2pt}
\end{tabular}
}
\parbox{\linewidth}{\textit{Note.} Disc. is the mean discomfort across all alternatives and agents. $\overline{K}_n$ is the mean number of alternatives per agent. Success rate (SR) is the fraction of instances with a feasible returned solution. Improvement rate (IR) is the fraction of feasible outputs for which the computed solution is better than the reference, i.e., $J_{\beta} < J_{\beta}^{\mathrm{r}}$. Both rates are obtained by running decentralized selection with an $8$ s budget.}
\end{table}

\cparagraph{Effect of reference-based plan generation}
To better understand the components of plan generation, we introduce the following ablations: \textit{No-Ref} removes the entire reference-based plan generation pipeline, including the reference plan, shared-constraint compatibility check, and neighborhood search. \textit{No-Search} omits only the neighborhood search. \textit{No-Pref} admits eligible alternatives without minimizing discomfort in Eq.~\eqref{eq:plan_filtering}. Table~\ref{tab:main-plan-pool-quality} shows that \textit{No-Ref} rarely produces a feasible solution and never improves upon the reference. \textit{No-Search} usually returns a feasible solution but never improves on the reference. In addition, compared with \textit{No-Pref}, \textsc{Compass} produces more alternatives per agent, lower mean pool discomfort, and a higher improvement rate.

\begin{figure}[!t]
    \centering
    \includegraphics[width=\linewidth]{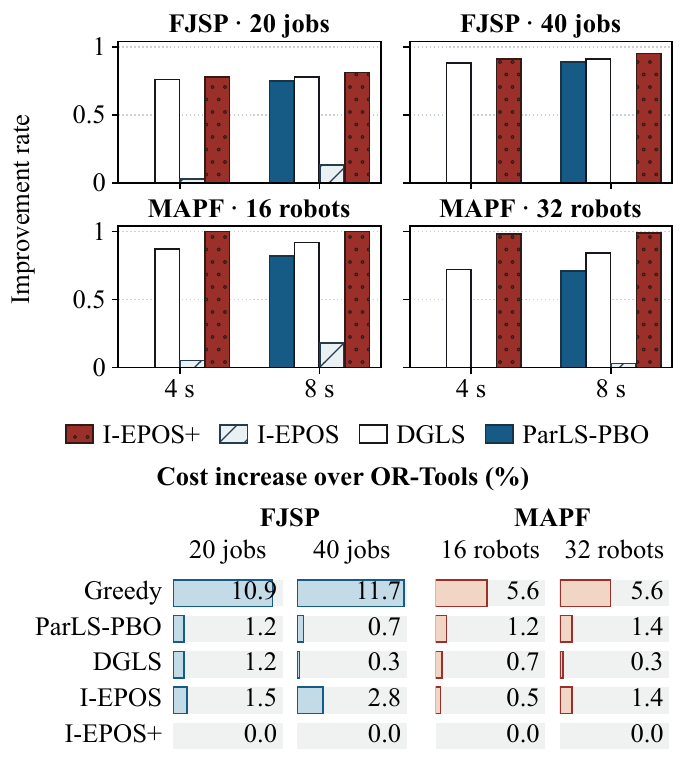}
    \caption{Improvement rates at 4 and 8~s (top) and percentage increases in combined cost $J_\beta$ for the 8~s runs relative to the OR-Tools selector's 120~s result (bottom).}
    \label{fig:success_rate} 
\end{figure}

\cparagraph{Temporary constraint violations}
This part evaluates our decentralized selection of \textsc{Compass} with temporary constraint violations, named as I-EPOS+. we keep the plan sets fixed, disable plan refinement, and use coordination time budgets of $4$ s and $8$ s. We then compare I-EPOS+ with other state-of-the-art distributed optimization methods of DGLS~\cite{deng2026gdba}, the earlier hard constraint I-EPOS~\cite{majumdar2023discrete}, and the parallel pseudo-Boolean solver ParLS-PBO~\cite{chen2024parls}. OR-Tools~\cite{cpsatlp} is also used as a centralized selector with a $120$ s timeout. Greedy uses OR-Tools to find feasible solutions with minimum discomfort. Figure~\ref{fig:success_rate} shows that I-EPOS+ improves on the reference more often than I-EPOS at both budgets. It achieves a higher improvement rate than I-EPOS ($94.0\%$ vs. $8.5\%$). This is because I-EPOS+ penalizes violations while permitting temporary constraint violations during exploration, while I-EPOS is more likely to stall in the first iteration and revert to the reference solution. Furthermore, under both $4$ s and $8$ s budgets, I-EPOS+ improves upon the reference more often and achieves smaller $J_\beta$ values than DGLS and ParLS-PBO. It matches the mean $J_\beta$ of 120 s OR-Tools selector to the reported precision.

\begin{figure}[!t]
    \centering
    \includegraphics[width=\linewidth]{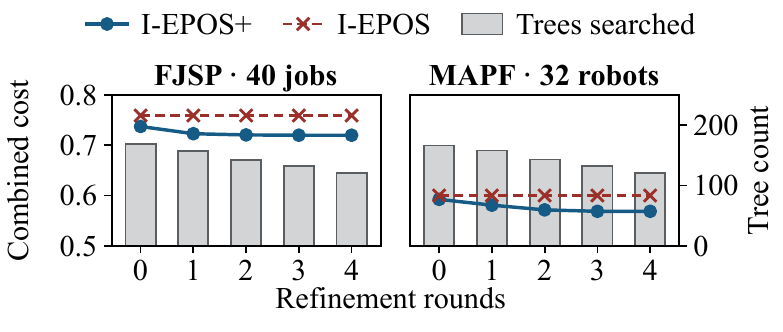}
    \caption{Combined cost $J_\beta$ (lines) and number of tree mappings explored (gray bars) as the number of refinement rounds varies under the same 8 s budget.}
    \label{fig:refinements}
\end{figure}

\cparagraph{Interaction between temporary violations and plan refinement}
This part aims to test whether spending part of a fixed time budget on refinement improves the final solution, and whether the benefit depends on allowing temporary constraint violations. For each instance in Figure~\ref{fig:refinements}, all runs start from the same feasible reference and the same sets of alternatives, with a total budget of 8~s. Note that runs without refinement use all 8~s to search over tree mappings, while runs with refinement use part of those 8~s to update the alternatives, leaving less time for tree search. The result shows that two to three refinement rounds reduce $J_\beta$ by $3.18\%$ relative to no refinement. Under the tested time budget, these results indicate that allocating computation to refinement is more effective than using the same time to sample additional tree mappings. Additionally, when temporary violations are removed, $J_\beta$ remains unchanged as the number of plan refinement rounds increases. Together, these results illustrate the mutually reinforcing interplay between temporary violations and plan refinement, improving the coordination outcome by $3.18\%$ for the same base plan sets.

% \cparagraph{Scalability}

\section{Conclusion}
This paper introduces \textsc{Compass} to improve the quality of the alternative plans available to each agent in decentralized multi-agent coordination. Experiments on FJSP and MAPF show that \textsc{Compass} achieves lower average discomfort at comparable system cost, which validates how reference-based plan generation and temporary constraint violations work together. First, \textsc{Compass} uses a feasible reference to help each agent generate alternatives that reflect its preferences under different bounds on the increase in system cost relative to the initial reference. These alternatives give agents more flexibility to find better feasible combinations during coordination. Moreover, allowing temporary constraint violations during search helps agents explore combinations that require several agents to change their plans. The best feasible solution found then serves as the working reference for refining the alternatives before the next round, improving the result of coordination further. Therefore, the reference serves as an anchor to link planning and coordination, two processes often treated separately, helping agents improve their joint solution over successive rounds. For multi-objective, multi-agent combinatorial optimization, this gives agents a way to search for feasible solutions that balance system performance and individual preferences without additional training.
% \textsc{Compass} can also take the initial reference as input and carries out the entire planning and coordination process in a decentralized manner.

\cparagraph{Limitations \& future work}
The present evaluation is limited to fixed instances with reproducibly generated preferences and plan-vector representations. Future work should examine changes in preferences and constraints, sensitivity to the quality of initial reference, and large-scale deployment.

\section{Acknowledgment}
This research is supported by a UKRI Future Leaders Fellowship (UKRI3495): \emph{Smart City Commons of Trustworthy Distributed Intelligence - ARTIO 2.0}.

\newpage
\bibliography{aaai2027}

% \clearpage
% \input{ReproducibilityChecklist}

\input{supplementary}

\end{document}

%% file: supplementary.tex
\onecolumn

\appendix
\setcounter{secnumdepth}{1}
\setcounter{section}{0}
\setcounter{figure}{0}
\setcounter{table}{0}
\setcounter{equation}{0}

\makeatletter
\@addtoreset{figure}{section}
\@addtoreset{table}{section}
\@addtoreset{equation}{section}
\makeatother

\renewcommand{\thesection}{\Alph{section}}
\renewcommand{\thefigure}{\Alph{section}.\arabic{figure}}
\renewcommand{\thetable}{\Alph{section}.\arabic{table}}
\renewcommand{\theequation}{\Alph{section}.\arabic{equation}}

\begin{center}
    {\LARGE \bfseries Supplementary Material for ``Decentralized Planning-Coordination Refinement via Exploration of Temporary Constraint Violations''}\\[0.5em]
\end{center}

\section{Experimental Details}
This section provides self-contained definitions of the benchmark domains, preference models, alternative generators, evaluation protocol, and implementation parameters.

\subsection{Problem Definitions and Evaluation Instances}
\cparagraph{FJSP}
The Flexible Job Shop Scheduling Problem (FJSP) contains jobs that must be processed on a limited set of machines. Each job consists of an ordered sequence of operations. Every operation has one or more eligible machines, and its processing time may depend on the selected machine. A solution must therefore determine both the machine assignment and start time of every operation while respecting operation precedence and machine capacity. In \textsc{Compass}, each job (or job owner) is one agent, and one alternative specifies the machine assignments and start times of all operations of that job. The system objective is the makespan. We mainly evaluate 200 instances for each of two settings: 20 jobs with 5 machines and 40 jobs with 10 machines.

\cparagraph{MAPF}
The Multi-Agent Path Finding (MAPF) problem requires agents to move from specified start vertices to specified goal vertices on a shared graph. A path may contain movement and waiting actions. Each individual path must remain within the map and time horizon, while a joint solution must avoid vertex conflicts and opposite-direction edge-swap conflicts. In \textsc{Compass}, each robot or vehicle is one agent, and one alternative is a complete time-indexed path. The system objective is the sum of costs, defined as the sum of individual arrival times. We mainly evaluate 1,000 maze instances on $21\times21$ maps with 16 or 32 agents.

\subsection{Domain-Specific Alternative Generation}
The initial reference is produced by OR-Tools CP-SAT for FJSP and LaGAT for MAPF. \textsc{Compass} retains the corresponding reference plan for every agent and generates a larger pool of individually valid raw alternatives. Reference-conditioned admission and neighborhood search then select at most $K_{\max}$ alternatives per agent.

\cparagraph{FJSP preference and raw alternatives}
For FJSP, agent $n$ is a job with $O_n$ operations. A raw machine chain is $\mathbf{c}_n=(m_{n,1},\ldots,m_{n,O_n})$, where $m_{n,o}\in\mathcal{M}_{n,o}$ is eligible for operation $o$. For every operation, exactly one eligible machine $m_{n,o}^{\star}$ is designated as preferred. Under low contention, the generator chooses the eligible machine with the smallest accumulated preferred load, using deterministic seeded tie-breaking. Under high contention, it chooses the eligible machine that appears most often in the instance's eligibility sets. Medium contention uses a deterministic mixture of the balanced and popular choices. The disutility is binary: $r_{n,o}(m_{n,o}^{\star})=0$ and $r_{n,o}(m)=1$ for every other eligible machine. The discomfort of a job plan averages this binary machine disutility over its operations:
\begin{equation}
    f_L(\mathbf{c}_n)=\frac{1}{O_n}\sum_{o=1}^{O_n}r_{n,o}(m_{n,o}).
    \label{eq:supp-fjsp-discomfort}
\end{equation}
Thus, a plan has zero discomfort only when every operation uses its preferred machine.

The raw generator constructs preferred, fast, and preference-weighted machine chains. Preference-weighted chains are generated by beam search using
\begin{equation}
    \mathbf{c}_n^{\alpha}\in\arg\min_{m_{n,o}\in\mathcal{M}_{n,o}}
    \sum_{o=1}^{O_n}\left[p_{n,o,m_{n,o}}+\alpha \cdot r_{n,o}(m_{n,o})\right],
    \label{eq:supp-fjsp-weighted}
\end{equation}
where $p_{n,o,m}$ is the processing time and larger $\alpha$ places more weight on preference alignment. Local variants replace the machines of at most $q$ operations in an anchor chain. Once a chain is selected, start times are constructed by scanning operations in precedence order and placing each operation no earlier than both its job-ready time and the corresponding anchor start time. The resulting plan respects job precedence; machine conflicts with other jobs are handled later by the reference-conditioned compatibility check.

\cparagraph{MAPF preference and raw alternatives}
For MAPF, agent $n$ has start $s_n$ and goal $t_n$. Under low contention, each agent prefers its own deterministic shortest route. Under medium contention, agents are distributed across $\lceil\sqrt{N}\rceil$ shared central waypoints. Under high contention, all agents share one free waypoint nearest the map center. For medium and high contention, the preferred route passes through the assigned shared waypoint when it is reachable. The preferred corridor $\mathcal{C}_n$ contains the free cells within corridor radius one of the compressed preferred route. Let $D_n(v)$ be the grid distance from vertex $v$ to $\mathcal{C}_n$, and let $\kappa$ be a distance scale. Waiting repetitions are removed when forming the compressed candidate path $\bar\pi_n$, so discomfort averages spatial deviation from the preferred corridor rather than repeated waiting. We use
\begin{equation}
    f_L(\pi_n)=\frac{1}{|\bar\pi_n|}\sum_{v\in\bar\pi_n}
    \min\left\{1,\frac{D_n(v)}{\kappa}\right\}.
    \label{eq:supp-mapf-discomfort}
\end{equation}
Remaining inside the preferred corridor yields zero discomfort, while spatial deviations from it increase discomfort.

The raw generator includes the preferred route, shortest-route variants, and preference-weighted shortest routes:
\begin{equation}
    \pi_n^{\alpha}\in\arg\min_{\pi:s_n\leadsto t_n}
    \sum_{v\in\pi}\left[1+\alpha \cdot \min\left\{1,\frac{D_n(v)}{\kappa}\right\}\right].
    \label{eq:supp-mapf-weighted}
\end{equation}
It also creates bounded local detours around an anchor route $\rho=(\rho_0,\ldots,\rho_L)$. For an internal index $h$, a free neighbor $u\in\mathcal{N}_G(\rho_h)$ is selected and reconnected to the route:
\begin{equation}
    \pi_n^{h,u}=(\rho_0,\ldots,\rho_{h-1})
    \oplus\operatorname{SP}(\rho_{h-1},u)
    \oplus\operatorname{SP}(u,t_n).
    \label{eq:supp-mapf-detour}
\end{equation}
Duplicate concatenation vertices and removable cycles are eliminated before validating the path. Waiting variants are constructed by repeating a vertex for one time step. Paths that are duplicates, invalid, over the time horizon, or outside the generation limits are discarded.

\subsection{Evaluation Protocol and Parameters}
All experiments were conducted on Ubuntu 20.04.6 using an Intel Xeon E-2378 CPU at 2.60 GHz with 8 physical cores, 16 threads, and 64 GB RAM. The implementation uses Python 3.10.20 and PyTorch 2.11.0+cpu where applicable. All methods run on CPU; reference generation uses five parallel workers.

Every method is evaluated on the same instances. Tree-based selections use matched agent-to-tree mapping seeds, so methods face the same sampled coordination structures. Reported means aggregate over instances and mapping seeds. Continuous paired metrics are compared using two-sided Wilcoxon signed-rank tests with Holm correction; paired binary outcomes, such as feasibility or improvement, use McNemar's test. Statistical significance is assessed at $p<0.05$. When confidence intervals are reported, they are $95\%$ bootstrap intervals over instances.

\begin{center}
    \captionof{table}{Common representation and domain-specific constraints.}
    \small
    \label{tab:benchmark_setting}
    \begin{tabular}{p{3.2cm}p{4.2cm}p{4.2cm}p{4.2cm}}
        \toprule
        \textbf{Component} & \textbf{Common representation} & \textbf{FJSP} & \textbf{MAPF} \\
        \midrule
        Agent & Decision unit with private preferences & Job & Robot or vehicle \\
        Alternative $\mathbf{p}_n^i$ & Local resource--time usage vector & Machine assignments and operation times & Path with optional waits \\
        Resource dimension & Shared resource at one time step & Machine occupancy & Vertex and directed-edge occupancy \\
        Raw generator & Domain-specific, individually valid plans & Machine-assignment and timing variants & Route deviations and wait insertion \\
        Shared violation $V$ & Unit-capacity excess & Machine overlap & Vertex or edge-swap conflict \\
        Discomfort $f_L$ & Normalized private preference penalty & Deviation from preferred machines & Spatial deviation from preferred corridor \\
        System objective $f_G$ & Domain-level performance & Makespan & Sum of costs \\
        \bottomrule
    \end{tabular}
\end{center}

\begin{center}
\small
\captionof{table}{Experimental and implementation parameters. Parameters are fixed unless the corresponding ablation explicitly varies them.}
\label{tab:parameter_settings}
\begin{tabular}{p{3.0cm}p{4.0cm}p{9.2cm}}
\toprule
\textbf{Component} & \textbf{Parameter} & \textbf{Value or description} \\
\midrule
General generation & Maximum initial set size & $K_{\max}=64$ alternatives per agent, including the retained reference. \\
General generation & Raw candidate trials & Up to $4K_{\max}=256$ trials per agent. \\
General generation & Discomfort strata & $\varepsilon \in\{0,0.2,0.4,0.6,0.8,1.0\}$, with a target quota of 10 raw candidates per stratum. These strata guide raw-pool diversity and are distinct from the performance-loss budgets used for reference-conditioned admission. \\
Preference generation & Preference contention & Low, Medium, or High; Medium by default. \\
General generation & Neighborhood search & Maximum neighborhood size $H_{\max}=4$. \\
Plan selection & Iterations per mapping & Five bottom-up/top-down iterations; mapping seeds are matched across selections. $7$ by default. \\
Plan selection & Objective and violation weights & Default $\beta=0.5$ and violation penalty $\lambda=100$. \\
Plan selection & Coordination budget & 8 s by default; the selection ablation additionally reports 4 s. \\
Plan selection & Centralized selector budget & OR-Tools receives 120 s. \\
Plan refinement & Default schedule & One 0.5 s refinement round at the midpoint of the 8 s coordination budget. \\
FJSP generation & Machine-change variants & At most two operation--machine replacements per candidate chain. \\
FJSP generation & Preference-weighted chains & $\alpha\in\{0.25,0.5,1,2,4\}$ in Eq.~\eqref{eq:supp-fjsp-weighted}. \\
MAPF generation & Route candidates & Eight shortest-path candidates and four local route-deviation or waiting variants. \\
MAPF generation & Route limits & Corridor radius 1, fallback-waypoint detour-ratio range $[1.05,1.30]$, and distance scale $\kappa=3.0$. \\
MAPF generation & Preference-weighted routes & $\alpha\in\{0.25,0.5,1,2,4\}$ in Eq.~\eqref{eq:supp-mapf-weighted}. \\
\bottomrule
\end{tabular}
\end{center}

\newpage
\section{Temporary Violations and Feasible Solutions in I-EPOS+}
\begin{figure}[htbp]
    \centering
    \includegraphics[width=0.8\linewidth]{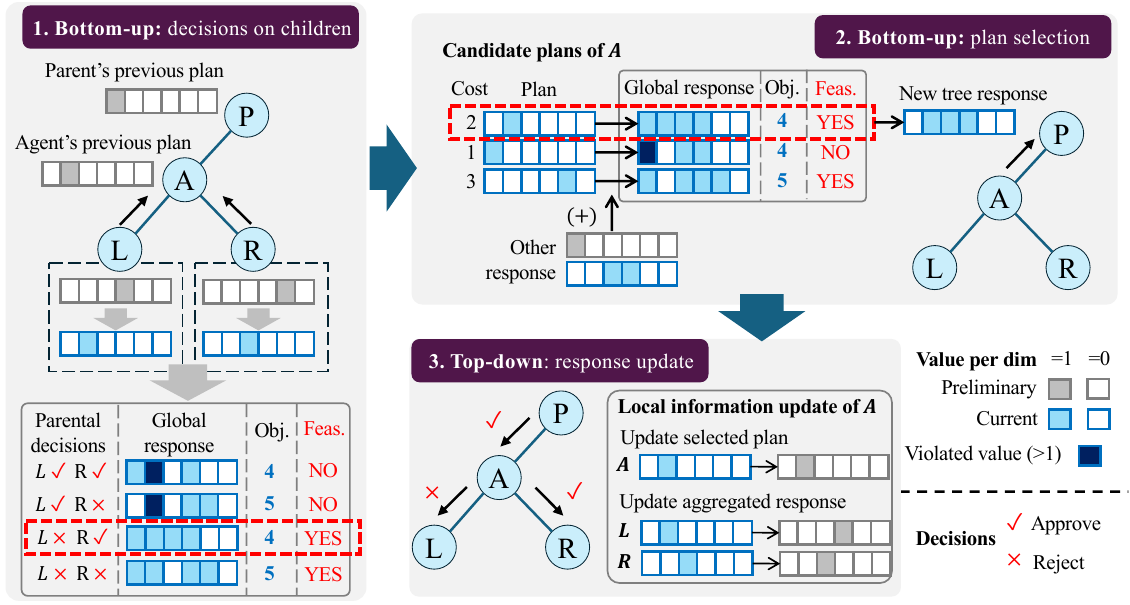}
    \caption{Example of decentralized alternative selection under shared constraint with parent $P$, agent $A$, and children $L$ and $R$. In the bottom-up phase, $A$ evaluates aggregate branch responses and selects a candidate using terms for the system objective, local discomfort, and constraint violations. In the top-down phase, approvals propagate so that descendants commit accepted changes or retain their previous selections.}
    \label{fig:plan_selection_process}
\end{figure}

I-EPOS+ is the constraint-aware selection used by \textsc{Compass}. Figure.~\ref{fig:plan_selection_process} shows an example how agents coordinate to select alternatives under shared constraint through the bottom-up and top-down process within a tree topology. 

\cparagraph{Branch approval}
At iteration $\tau$, let $\boldsymbol{\delta}\in\{0,1\}^{|\mathrm{C}(n)|}$ indicate the child changes approved by agent $n$. Let $\mathbf{x}_n^{(\tau)}(\boldsymbol{\delta})$ be the resulting complete provisional selection and $\mathbf{g}_n^{(\tau)}(\boldsymbol{\delta})$ its aggregate usage. Agent $n$ selects
\begin{equation}
\begin{aligned}
    \tilde{\boldsymbol{\delta}}_n^{(\tau)} =
    \arg \min_{\boldsymbol{\delta}}
    \left[
    J_\beta(\mathbf{x}_n^{(\tau)}(\boldsymbol{\delta}))
    +\lambda \cdot V(\mathbf{g}_n^{(\tau)}(\boldsymbol{\delta}))
    \right],
\end{aligned}
\end{equation}
\begin{equation}
    V(\mathbf{g})=\sum_{d=1}^{D}\max(0,g_d-1).
    \label{eq:supp-violation}
\end{equation}
where $\lambda>0$ penalizes shared-constraint violations. For a child-subtree change $\Delta\mathbf{t}_c^{(\tau)}=\mathbf{t}_c^{(\tau)}-\mathbf{t}_c^{(\tau-1)}$, the aggregate excluding agent $n$ is formulated as:
\begin{equation}
        \mathbf{o}_n^{(\tau)}(\boldsymbol{\delta}) = 
        \mathbf{g}^{(\tau-1)}
        +
        \sum_{c\in\mathrm{C}(n)}
        \delta_c \cdot
        \Delta\mathbf{t}_c^{(\tau)}
        -
        \mathbf{p}_n^{(\tau-1)},
\end{equation}
with $\mathbf{g}_n^{(\tau)}(\boldsymbol{\delta})=\mathbf{o}_n^{(\tau)}(\boldsymbol{\delta})+\mathbf{p}_n^{(\tau-1)}$. The violation term ranks temporarily infeasible proposals without allowing them to replace the feasible solution.

\cparagraph{Local alternative choice}
Given the approved branches, let $\mathbf{o}^{(\tau)}=\mathbf{o}_n^{(\tau)}(\tilde{\boldsymbol{\delta}}_n^{(\tau)})$. Agent $n$ selects an index of a plan:
\begin{equation}
    i_n^\star=
    \arg\min_{i\in\{1,\ldots,K_n\}}
    [
    (1-\beta) \cdot \widehat f_G(\mathbf{o}^{(\tau)}+\mathbf{p}_n^i)
    + \frac{\beta}{N} \cdot f_L(\mathbf{p}_n^i)
    +\lambda \cdot \Delta V(\mathbf{o}^{(\tau)},\mathbf{p}_n^i)
    ],
    \label{eq:epos_new_select_plan}
\end{equation}
where $\Delta V(\mathbf{o},\mathbf{p})=V(\mathbf{o}+\mathbf{p})-V(\mathbf{o})$. The factor $1/N$ matches the average discomfort in Eq.~\eqref{eq:compass_model}, and the discomfort of the other agents is constant with respect to $i$. \textsc{Compass} searches over sampled tree mappings until the time limit and returns the best solution accepted by the exact feasibility checker. Because the reference remains available as a fallback, the returned solution is feasible.

\cparagraph{Search proposals versus the feasible solution}
I-EPOS+ maintains two logically distinct objects. The search proposal is the current tree-structured combination explored by the bottom-up and top-down passes; it may be temporarily infeasible. The feasible solution is the best fully feasible joint solution found so far and is initialized by the retained reference. A proposal is ranked by $J_\beta+\lambda V$, so an infeasible proposal can remain in the search when it has a small violation and provides a useful transition toward another combination. However, a proposal replaces the feasible solution only when a complete feasibility check gives $V=0$ and its $J_\beta$ value improves the solution. Consequently, temporary violations affect exploration but never the feasibility of the returned solution.

This distinction is essential when a beneficial change requires several agents to move together. Requiring every intermediate proposal to satisfy $V=0$ can reject the first agent's change and repeatedly restore the reference. Penalized temporary violations allow the intervening combination to be explored until compensating changes from other agents produce a feasible joint solution.

\cparagraph{Incremental violation evaluation}
When agent $n$ switches from its previous alternative to candidate $i$, only resource dimensions whose usage changes need to be reevaluated. Let
\begin{equation}
    \mathcal{D}_{n,i}^{(\tau)}=
    \{d\mid p_{n,d}^{i}\neq p_{n,d}^{x_n(\tau-1)}\}.
\end{equation}
If all unchanged dimensions are known from the current aggregate, the candidate-dependent change is computed over $\mathcal{D}_{n,i}^{(\tau)}$; the implementation performs a complete check before a proposal can update the feasible solution. For FJSP and MAPF, respectively,
\begin{align}
    V^{\mathrm{FJSP}}(\mathbf{g})
    &=\sum_{k\in\mathcal{M}}\sum_t\max(0,g_{k,t}-1),\\
    V^{\mathrm{MAPF}}(\mathbf{g})
    &=\sum_{v\in\mathcal{V}}\sum_t\max(0,g_{v,t}-1)
      +\sum_{\{u,v\}\in\mathcal{E}}\sum_t
      \max(0,g_{u,v,t}+g_{v,u,t}-1).
\end{align}
Thus, zero violation means no machine overlap in FJSP and no vertex or opposite-direction edge conflict in MAPF.

\begin{proposition}
If the retained reference is globally feasible and only complete proposals with zero violation may update the feasible solution, I-EPOS+ always returns a globally feasible solution.
\end{proposition}
\begin{proof}
The solution is initialized by the feasible reference. A solution update is allowed only after the complete proposal passes the shared-constraint check. Hence every solution is feasible by induction. The returned solution is the best stored solution and is therefore feasible, even if some intermediate search proposals were temporarily infeasible.
\end{proof}

\cparagraph{Multiple tree mappings}
Agent positions in the coordination tree affect decision order, observable subtree aggregates, and the combinations that can be reached~\cite{nikolic2019structural}. I-EPOS+ therefore samples multiple random agent-to-tree mappings. Each mapping runs for five bottom-up/top-down iterations, subject to the overall time budget. The feasible solution is shared across mappings, and the selection returns the best feasible solution found before the budget expires.

\cparagraph{Refinement of alternative plans}
At a scheduled refinement point, \textsc{Compass} uses the current feasible solution as a working reference. For each agent, the plan generation makes a small individually valid change to the selected plan while holding the other solution plans fixed. An FJSP refinement may change an eligible machine or an operation time; a MAPF refinement may remove an unnecessary wait or adjust route timing. A refined plan is added to the agent's working alternative set only if the resulting joint plan is feasible and does not increase $J_\beta$. Coordination then resumes with the enlarged working sets. The base alternative sets are not overwritten, so separate queries with different $\beta$ values begin from the same base sets and may produce different refined working sets.

\section{Extended Experimental Results}
\subsection{Selection Comparison Protocol}
The selection comparison fixes the generated base plan sets and disables plan refinement. I-EPOS+ is compared with standard I-EPOS, DGLS, and ParLS-PBO under matched 4 s and 8 s coordination budgets. OR-Tools is a centralized selector with a 120 s timeout. Greedy uses OR-Tools to identify feasible combinations that prioritize minimum discomfort rather than the combined objective. Every alternative set retains the initial reference plan, so a feasible fallback exists even when a selection does not discover a new feasible combination.

Success rate is the fraction of instances for which a selection returns a feasible solution. Improvement rate is computed only over feasible outputs and is the fraction satisfying $J_\beta<J_\beta^{\mathrm{r}}$, where $J_\beta^{\mathrm{r}}$ is the objective of the retained reference. The table below reports the 8 s results at $\beta=0.5$; the 4 s evaluation uses the same alternatives, mappings, and metric definitions.

\begin{center}
\captionof{table}{Selection performance with fixed base alternatives and no refinement. Obj. is makespan for FJSP and sum of costs for MAPF; Disc. is average discomfort. Lower is better for all three metrics.}
\label{tab:scenario_comparison}
\resizebox{\textwidth}{!}{%
\begin{tabular}{l|ccc|ccc!{\vrule width 1.2pt}ccc|ccc}
    \Xhline{1.2pt}
    \multirow{2}{*}{Method}
    & \multicolumn{6}{c!{\vrule width 1.2pt}}{\textbf{FJSP}}
    & \multicolumn{6}{c}{\textbf{MAPF}} \\
    \cline{2-13}
    & \multicolumn{3}{c|}{20 jobs, 5 machines}
    & \multicolumn{3}{c!{\vrule width 1.2pt}}{40 jobs, 10 machines}
    & \multicolumn{3}{c|}{16 agents, maze}
    & \multicolumn{3}{c}{32 agents, maze} \\
    \hline
    & Obj. & Disc. & $J_\beta$ & Obj. & Disc. & $J_\beta$
    & Obj. & Disc. & $J_\beta$ & Obj. & Disc. & $J_\beta$ \\
    \hline
    \rowcolor{blue!10}
    OR-Tools (120 s) & 196 & 0.386 & 0.738 & 403 & 0.374 & 0.737
    & 302 & 0.205 & 0.585 & 642 & 0.289 & 0.592 \\
    Greedy & 250 & 0.109 & 0.847 & 502 & 0.205 & 0.853
    & 342 & 0.094 & 0.618 & 698 & 0.164 & 0.625 \\
    ParLS-PBO (8 s) & 197 & 0.392 & 0.746 & 407 & 0.373 & 0.742
    & 306 & 0.208 & 0.592 & 650 & 0.294 & 0.600 \\
    DGLS (8 s) & 196 & 0.393 & 0.746 & 404 & 0.374 & 0.739
    & 305 & 0.205 & 0.589 & 642 & 0.292 & 0.594 \\
    I-EPOS (8 s) & 188 & 0.420 & 0.748 & 400 & 0.414 & 0.758
    & 301 & 0.269 & 0.588 & 643 & 0.318 & 0.600 \\
    \rowcolor{earthyellow!10}
    \textbf{I-EPOS+ (8 s)} & 196 & 0.386 & \textbf{0.738} & 403 & 0.374 & \textbf{0.737}
    & 302 & 0.205 & \textbf{0.585} & 642 & 0.289 & \textbf{0.592} \\
    \Xhline{1.2pt}
\end{tabular}}
\end{center}

The table separates system performance from discomfort: a lower value in one component need not lower $J_\beta$ if the other component deteriorates. Across the fixed-set selection experiment, temporary-violation exploration raises the improvement rate from $8.5\%$ for I-EPOS to $89.38\%$ for I-EPOS+ and lowers the combined objective by $13.53\%$ on the per-instance relative-improvement measure. ParLS-PBO often spends the short budget searching for a feasible combination, whereas I-EPOS+ always retains the feasible reference solution and can use infeasible proposals only as intermediate search states.

\subsection{Runtime and Scaling Performance}
\begin{center}
\captionof{table}{Computational cost and solution quality across the evaluated settings. $\overline{K}_n$ is the mean initial number of alternatives per agent. $T_{\mathrm{r}}$ is reference solving time, $T_{\mathrm{gen}}$ is initial plan generation time, and $T_{\mathrm{tree}}$ is selection time per sampled tree mapping. The final column reports the relative improvement in the combined objective over the retained reference, $100(J_\beta^{\mathrm{r}}-J_\beta)/J_\beta^{\mathrm{r}}$; positive values indicate improvement.}
\label{tab:runtime_breakdown}
\begin{tabular}{lccccc}
\toprule
Setting & $\overline{K}_n$ & $T_{\mathrm{r}}$ (s) & $T_{\mathrm{gen}}$ (s) & $T_{\mathrm{tree}}$ (s) & $J_\beta$ improvement (\%) \\
\midrule
FJSP, 20 jobs, 5 machines & 53 & 60.0 & 0.966 & 0.118 & 2.66 \\
FJSP, 40 jobs, 10 machines & 64 & 60.0 & 9.316 & 0.332 & 4.11 \\
MAPF, maze ($21\times21$), 16 agents & 44 & 30.0 & 13.66 & 0.120 & 4.61 \\
MAPF, maze ($21\times21$), 32 agents & 25 & 30.0 & 24.38 & 0.142 & 10.76 \\
\midrule
20 jobs, 5 machines & 128 & 60.0 & $2.012$ & $0.121$ & 2.53 \\
100 jobs, 20 machines & 64 & 60.0 & $20.36$ & $1.277$ & 6.66  \\
Warehouse (23$\times$23), 64 agents & 12 & 30.0 & $105.4$ & $0.207$ & 1.35 \\
City (192$\times$192), 64 agents & 60 & 30.0 & $243.0$ & $2.48$ & 9.74 \\
City (192$\times$192), 128 agents & 49 & 30.0 & $896.4$ & $4.23$ & 7.03 \\
\bottomrule
\end{tabular}
\end{center}

Table~\ref{tab:runtime_breakdown} jointly evaluates computational cost and the quality of the resulting solution. For the four primary settings, reference solving plus initial plan generation takes 43.66--69.32 s. The additional settings increase the number of alternatives, agents, or map size to examine scaling behavior. Plan generation and per-tree selection generally become more expensive as the instances grow, with the most dense warehouse maps and the largest increase occurring on the city maps (e.g., $ost003d$). These reference-solving and generation costs are paid once, after which the base alternatives can be reused for further system--preference queries. The positive $J_\beta$ improvements across all settings, ranging from $1.35\%$ to $10.76\%$, show that the evaluated runs improve upon their retained feasible references while incurring the reported computational costs.

\subsection{Preference-Aware Generation}
The \textit{No-Pref} ablation removes preference-aware filtering: eligible raw alternatives are admitted without minimizing discomfort. This comparison isolates whether reference compatibility alone is sufficient or whether private preferences must also guide which alternatives enter the local decision spaces.

\begin{center}
    \centering
    \includegraphics[width=0.85\linewidth]{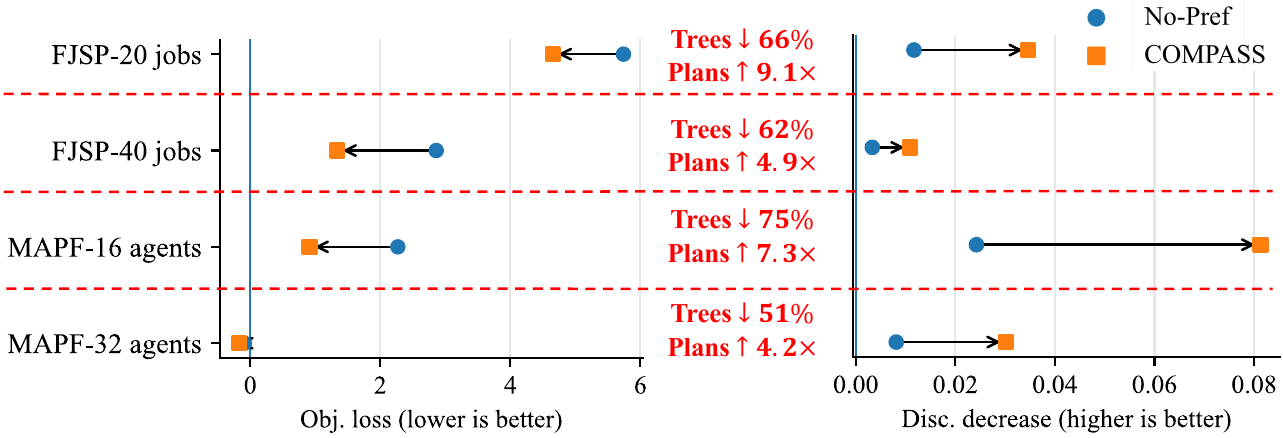}
    \captionof{figure}{Effect of preference-aware generation. The panels compare the system objective, average discomfort relative to the reference, number of sampled tree mappings, and number of alternatives for \textsc{Compass} and \textit{No-Pref}.}
    \label{fig:no_preference}
\end{center}

\subsection{Preference Contention}
The contention experiment uses the complete 8 s \textsc{Compass} procedure with one 0.5 s refinement round at the midpoint. The reported MAPF contention results use LaCAM3, matching the current experimental configuration.

\begin{center}
\small
\captionof{table}{Effect of preference contention on FJSP-40 and MAPF-32. Values are means over ten matched instances per domain.}
\label{tab:preference_contention}
\begin{tabular*}{\textwidth}{@{\extracolsep{\fill}}p{5.4cm}cccccc@{}}
\toprule
\multirow{2}{*}{\textbf{Metric}}
& \multicolumn{3}{c}{\textbf{FJSP, 40 jobs}}
& \multicolumn{3}{c}{\textbf{MAPF, 32 robots}} \\
\cmidrule(lr){2-4}\cmidrule(lr){5-7}
& \textbf{Low} & \textbf{Medium} & \textbf{High}
& \textbf{Low} & \textbf{Medium} & \textbf{High} \\
\midrule
Top-2 preferred-machine share (\%)
& 21.17 & 40.74 & 81.43 & -- & -- & -- \\
Preferred-corridor overlap (\%)
& -- & -- & -- & 8.25 & 17.89 & 22.97 \\
Minimum alternative discomfort
& 0.324 & 0.344 & 0.369 & 0.224 & 0.266 & 0.285 \\
$J_\beta$ improvement over reference (\%)
& 3.60 & 4.11 & 2.31 & 8.67 & 10.76 & 11.38 \\
\bottomrule
\end{tabular*}
\end{center}

Top-2 preferred-machine share is the fraction of flexible FJSP operations whose preferred machine is one of the two most frequently preferred machines in that instance. Preferred-corridor overlap is the mean pairwise Jaccard similarity $|\mathcal{C}_i\cap\mathcal{C}_j|/|\mathcal{C}_i\cup\mathcal{C}_j|$ between agents' preferred MAPF corridors. Minimum alternative discomfort first takes $\min_{\mathbf{p}\in\mathcal{P}_n}f_L(\mathbf{p})$ for each agent and then averages over agents and instances. 

The contention controls changed the degree to which agents preferred the same resources: the FJSP Top-2 preferred-machine share rose from $21.17\%$ under low contention to $81.43\%$ under high contention, while MAPF preferred-corridor overlap rose from $8.25\%$ to $22.97\%$. These changes verify that the settings induce progressively stronger preference contention. In FJSP, minimum alternative discomfort increased from $0.324$ to $0.369$ as contention rose, indicating that stronger concentration on popular machines reduced the availability of low-discomfort alternatives. In MAPF, it increased from $0.224$ to $0.285$ because shared preferred corridors are harder to satisfy simultaneously. \textsc{Compass} improved over the retained reference at every level: $0.23$--$0.45\%$ for FJSP and $1.67$--$2.38\%$ for MAPF. These results provide evidence that \textsc{Compass} adapts across the tested contention settings.

% \subsection{Sensitivity to the Violation Penalty}
% \label{sec:penalty_sensitivity}
% We vary the penalty weight $\lambda$ in the I-EPOS+ search score $J_\beta+\lambda V$ on the FJSP with 40 jobs and MAPF with 32 robots. For each instance and seed, all penalty settings use the same reference solution and base alternative sets. We fix $\beta=0.5$, and give the selection 8 second per run with refinement disabled. The success rate measures the fraction of runs in which the search finds a feasible joint selection within the budget.

% \begin{center}
% \small
% \captionof{table}{Success rate of I-EPOS+ under different violation penalties with fixed alternative sets and no refinement.}
% \label{tab:penalty_sensitivity}
% \begin{tabular}{lccccc}
% \toprule
% Setting & $\lambda=0$ & $\lambda=1$ & $\lambda=10$
%         & $\lambda=100$ & $\lambda=1000$ \\
% \midrule
% FJSP, 40 jobs   & 0.00 & 0.92 & 1.00 & 1.00 & 1.00 \\
% MAPF, 32 robots & 0.34 & 0.95 & 0.99 & 0.99 & 0.99 \\
% \bottomrule
% \end{tabular}
% \end{center}

% Table~\ref{tab:penalty_sensitivity} shows that a positive penalty improved the ability of the selection to find feasible combinations in both settings. At $\lambda=1$, the success rate increases from $0.00$ to $0.92$ in FJSP and from $0.34$ to $0.95$ in MAPF. The results are unchanged when the weight is higher than $10$. The default $\lambda=100$ therefore lies in a range where the tested weights give the same reported feasibility rates.